\documentclass[10pt,twocolumn,letterpaper]{article}

\usepackage{wacv}                         

\newcommand{\new}[1]{{\color{blue}#1}}
\renewcommand{\new}[1]{#1}   

\def\x{{\mathbf x}}
\newcommand{\RepKD}{RepKD}

\newcommand{\figorbox}[3]{%
  \IfFileExists{#2}%
    {\includegraphics[width=#1]{#2}}%
    {\fbox{\parbox[c][#3][c]{\dimexpr #1-2\fboxsep-2\fboxrule\relax}%
      {\centering\small Missing figure: \texttt{\detokenize{#2}}\par}}}}

\definecolor{wacvblue}{rgb}{0.21,0.49,0.74}
\usepackage[pagebackref,breaklinks,colorlinks,allcolors=wacvblue]{hyperref}

\def\wacvPaperID{*****} 
\def\confName{WACV}
\def\confYear{2027}

\title{How Much of the Teacher Survives? Student Capacity and Transfer Data in Distilling Anti-Spoofing Capability from XLS-R}

\author{Jaskirat Sudan \qquad Surya Subramani \qquad Hafiz Malik\\
ISSF Lab, University of Michigan--Dearborn, USA}

\begin{document}
\maketitle

\begin{abstract}
Large self-supervised speech models learn general-purpose representations
that, although never trained on spoofed audio, support strong audio deepfake
detection. It remains unclear how much of this anti-spoofing capability can
be distilled into substantially smaller models. We study this question
through task-agnostic representational knowledge distillation from a frozen
XLS-R 1B teacher into five controlled XLS-R-style students of 25M to 315M
parameters, varying the amount of unique transfer speech from 50 to 978~h
under a fixed teacher-supervision budget. Measured as the EER gap to the
teacher under an identical \new{frozen linear probe} on five anti-spoofing benchmarks,
student capacity dominates: the mean gap shrinks from 4.6 to 2.1
percentage points between 47M and \new{315M} parameters under this budget, while
twentyfold more unique speech changes it by at most 1.2 points. The residual
gap is benchmark-dependent: the largest \new{student comes} within about half a
point of the teacher on ASVspoof 2019 LA and \new{matches} it on In-the-Wild, but
\new{remains} 3 to 6 points behind on ASVspoof 2021 DF and ASVspoof~5, the two
benchmarks on which \new{its} representations of spoofed audio are least
faithful to the teacher.
\end{abstract}

\section{Introduction}
\label{sec:intro}

Self-supervised learning (SSL) has enabled large speech encoders to acquire
transferable representations directly from unlabeled audio.
wav2vec~2.0~\cite{baevski2020wav2vec} and its multilingual extension
XLS-R~\cite{babu2022xlsr} have become strong front-ends for a wide range of
speech processing tasks, including the detection of synthetic and converted
speech~\cite{tak2022wav2vec,wang2022investigating}. These models are
pretrained without any spoofing data, so their anti-spoofing capability
emerges from generic speech representation learning at large scale. This
raises a basic question: how much of that capability can a substantially
smaller model inherit from such a teacher?

Knowledge distillation (KD) offers a direct way to study this by
transferring information from a large pretrained teacher into a smaller
student. Speech
representation-distillation methods such as
DistilHuBERT~\cite{chang2022distilhubert}, FitHuBERT~\cite{lee2022fithubert}
and USAD~2.0~\cite{chang2026usad2} demonstrate that compact students can
inherit useful representations from larger models. Representation-level KD,
however, introduces several design choices, including which internal teacher
representations should supervise the student and how densely such
supervision should be applied throughout network depth. It also leaves open
how much of what makes the teacher a good spoofing detector actually
survives in the student.

A second question concerns the interaction between student capacity and
transfer-data availability. Increasing the amount of transfer speech often
also increases the total amount of teacher supervision received by the
student, confounding source-data diversity with training exposure. A student
trained on a larger corpus may therefore improve because it encounters more
unique speech, because it receives more optimization updates, or both.
Consequently, it remains unclear how much \emph{unique transfer speech} is
required by students of different capacities when total teacher-supervised
exposure is held fixed.

We study these questions in a controlled setting.
A frozen XLS-R 1B teacher supervises a family of XLS-R-style students
spanning approximately 25M to 315M parameters. Transfer speech is drawn from
the English portion of Emilia~\cite{he2024emilia}, whose web- and
podcast-derived recordings provide broad variation in speakers, speaking
styles, and acoustic conditions. Five nested transfer pools contain 50, 100,
250, 500, and 978 crop-hours of distinct source speech per traversal.
Crucially, every capacity--data configuration receives exactly 5000
crop-hours of teacher-supervised audio. Thus, increasing the transfer pool
changes the amount of unique speech available to the student without
changing the total number of 10-s training examples or optimizer updates.
Following distillation, every encoder is frozen and evaluated using the same
shallow anti-spoofing probe across five benchmarks. The probe serves as a
fixed measuring instrument for the encoder rather than as a detector to be
optimized: because the pooling, classifier, and training data are identical
for every encoder, differences in EER reflect differences in the
representations alone. Rather than ranking the students against each other,
we express every result relative to the teacher, and we measure how
faithfully each student reproduces the teacher on bona fide and on spoofed
audio.

Our contribution is therefore a controlled study of how student capacity and
unique transfer-data availability govern the preservation of
detection-relevant information under a fixed teacher-supervision budget.
We find that capacity
dominates \new{under this budget}, that unique
transfer speech is a secondary factor that does not compensate for missing
capacity, and that the residual gap to the teacher concentrates on specific
benchmarks. Audio deepfake detection is used as the downstream evaluation
setting; our objective is not to introduce a new distillation loss or a
task-specific state-of-the-art detector.

\new{For each of the five students, the trained model with the lowest mean
EER over the five evaluation benchmarks, across transfer pools and seeds, is
available at \url{https://huggingface.co/jaskiratsudan/repkd-xlsr1b-students}.}

\section{Related Work}
\label{sec:related}

\subsection{SSL front-ends for spoofing detection}

Wang and
Yamagishi~\cite{wang2022investigating} showed that features from pretrained
SSL encoders, even when kept frozen and paired with light back-ends,
generalize considerably better to unseen attacks, and Tak
\etal~\cite{tak2022wav2vec} obtained strong results by fine-tuning a
wav2vec~2.0 front-end with data augmentation. Generalization nevertheless remains the
central difficulty: detectors trained on ASVspoof data degrade sharply on
recordings collected in the wild~\cite{muller2022does}, and recent
benchmarks add codec conditions and newer attacks~\cite{wang2024asvspoof5}.
This motivates compressing a large SSL encoder and evaluating the result
out of domain.

\subsection{Speech representation distillation}

Knowledge distillation~\cite{hinton2015distilling} trains a student to
imitate a teacher. For speech SSL models, DistilHuBERT~\cite{chang2022distilhubert}
uses a shallow student with prediction heads that regress several teacher
layers, while FitHuBERT~\cite{lee2022fithubert} uses intermediate
representation matching to compress speech SSL models into thinner and deeper
students. Ashihara \etal~\cite{ashihara2022deep} compared deep and wide
student architectures of similar size for task-agnostic distillation and
found that the student's shape, not only its parameter count, affects
downstream performance, and
DPHuBERT~\cite{peng2023dphubert} combines distillation with structured
pruning. These students are typically evaluated on the SUPERB
benchmark~\cite{yang2021superb}, which does not include spoofing detection.
USAD~2.0~\cite{chang2026usad2} studies representation-distilled encoders
across multiple capacities for broad audio understanding. Liu
\etal~\cite{liu2024efficient} study model--data scaling under a fixed compute
budget for SSL pretraining rather than teacher--student representation
transfer. Our setting instead fixes the teacher, student architecture family,
optimization budget, and downstream probe, while varying student capacity and
the amount of unique transfer speech.

\subsection{Knowledge distillation for anti-spoofing}

KD has also been applied directly to spoofing detection. One-Class Knowledge
Distillation (OCKD)~\cite{lu2024ockd}, for example, transfers task-specific
anti-spoofing information from a spoofing teacher to a compressed student.
Our setup differs in that the teacher is a generic frozen speech foundation
model and no spoofing labels or spoofed audio are used during \RepKD{}. We
therefore evaluate how much anti-spoofing information survives
\emph{task-agnostic} representation distillation rather than
detector-specific KD.

\section{Representational Knowledge Distillation}
\label{sec:method}

\begin{figure*}[t]
\centering
\figorbox{\textwidth}{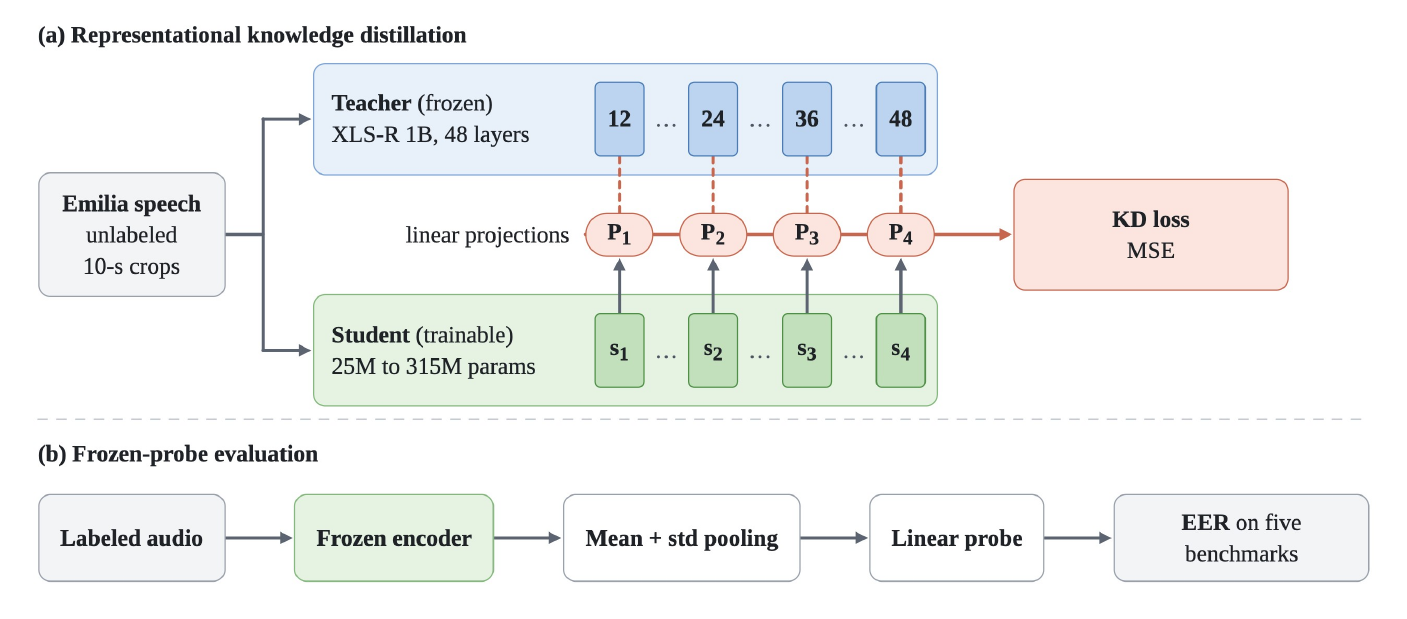}{3.0in}
\caption{\new{Overview of the study. (a)~Representational knowledge
distillation: a randomly initialized student learns to reproduce layers 12,
24, 36 and 48 of the frozen XLS-R 1B teacher on unlabeled 10-s Emilia crops.
Linear projections $P_1,\dots,P_4$ map the matched student layers
$s_1,\dots,s_4$, which depend on the student's depth
(Table~\ref{tab:students}), to the teacher's width, and the KD loss averages
the four MSE
terms (Eq.~\eqref{eq:kdloss}). (b)~Frozen-probe evaluation: after
distillation the projections are discarded, and each frozen encoder (student,
teacher, or pretrained reference) is summarized by mean and standard
deviation pooling of its last layer. A linear probe trained on labeled bona
fide and spoofed audio from ASVspoof 2019 LA then gives the EER on the five
benchmarks.}}
\label{fig:method}
\end{figure*}

Representational knowledge distillation (\RepKD{}) trains a randomly
initialized student encoder to reproduce the hidden representations of a
frozen pretrained teacher on unlabeled speech. No task labels and no
self-supervised objective are used; the only training signal is the
teacher's hidden states at selected depths \new{(Figure~\ref{fig:method}a)}. The teacher is a frozen XLS-R 1B
encoder~\cite{babu2022xlsr} containing 48 Transformer layers with hidden
dimension 1280. Two design choices follow: which teacher layers supervise
which student layers, and how to compare representations of different
widths.

\subsection{Intermediate representation matching}

We supervise the student at $K$ matched teacher--student locations
distributed uniformly over their respective Transformer depths. To choose $K$, we use a representative
94M-parameter student with 12 Transformer layers, whose depth permits a
clean, uniform correspondence with the 48-layer teacher: student layer $s$
is matched to teacher layer $4s$. We compare $K\in\{1,2,4,6,12\}$
supervision points: the last layer only ($K=1$); layers 6 and 12 ($K=2$);
layers 3, 6, 9 and 12 ($K=4$); every second layer ($K=6$); and every layer
($K=12$). All configurations use the same student
architecture and differ only in the number and placement of the matches.

For an input waveform $\x$, let
$H^{S}_{s_i}(\x)\in\mathbb{R}^{T\times d_S}$ denote the hidden sequence from
student layer $s_i$, and let $H^{T}_{t_i}(\x)\in\mathbb{R}^{T\times1280}$
denote the corresponding teacher representation. The student hidden
dimension $d_S$ is smaller than the teacher's 1280 dimensions (768 for the
94M student), so the two cannot be compared directly. Each matched student
representation is therefore mapped into the teacher space by an independent,
training-only linear projection $P_i\in\mathbb{R}^{1280\times d_S}$. For a
configuration containing $K$ matched locations, the distillation objective is
\begin{equation}
\mathcal{L}_{\mathrm{KD}}^{(K)}
=\frac{1}{K}\sum_{i=1}^{K}
\operatorname{MSE}\left(H^{S}_{s_i}(\x)\,P_i^{\top},\;H^{T}_{t_i}(\x)\right).
\label{eq:kdloss}
\end{equation}
The loss is averaged over the $K$ matched locations so that increasing
supervision density does not trivially scale the magnitude of the training
objective. The teacher remains frozen throughout distillation. The projection
heads are used only to compute the representation-matching objective and are
discarded after training; consequently, they do not contribute to the
reported inference-time student parameter counts. Based on the study in
Section~\ref{sec:res_density}, all main experiments use $K=4$ with teacher
layers $\{12,24,36,48\}$.

\subsection{Controlled student family}

All students belong to a single controlled XLS-R-style architecture family.
They share the same seven-layer convolutional feature encoder with channels
$[512,512,512,512,512,512,512]$, kernels $[10,3,3,3,3,2,2]$, strides
$[5,2,2,2,2,2,2]$, LayerNorm feature extraction, biased convolutions,
stable/pre-LayerNorm Transformer blocks, GELU activation, and positional
convolution. Only Transformer depth, hidden dimension, feed-forward
dimension, and attention-head count scale with student capacity
(Table~\ref{tab:students}). The feed-forward dimension is maintained at four
times the Transformer hidden dimension, while the 64-dimensional
attention-head width is preserved throughout the family. All students are
randomly initialized.

\begin{table}[t]
\centering
\caption{Controlled XLS-R-style student family. Parameter counts exclude
training-only KD projection heads. KD layers are the student layers matched
to teacher layers 12, 24, 36 and 48.}
\label{tab:students}
\resizebox{\columnwidth}{!}{%
\begin{tabular}{lrrrrrl}
\toprule
Student & Params & Layers & Hidden & FFN & Heads & KD layers \\
\midrule
Tiny         & 25.49M  & 6  & 512  & 2048 & 8  & 2, 3, 5, 6 \\
Medium       & 47.21M  & 8  & 640  & 2560 & 10 & 2, 4, 6, 8 \\
Large        & 94.38M  & 12 & 768  & 3072 & 12 & 3, 6, 9, 12 \\
Intermediate & 184.72M & 18 & 896  & 3584 & 14 & 5, 9, 14, 18 \\
Very Large   & 315.44M & 24 & 1024 & 4096 & 16 & 6, 12, 18, 24 \\
\bottomrule
\end{tabular}}
\end{table}

The Large configuration uses the Transformer dimensions of wav2vec~2.0 Base
while retaining the common XLS-R-style architectural conventions. The Very
Large configuration matches the XLS-R 300M encoder architecture exactly, which
allows a direct comparison between distillation and pretraining at identical
architecture. The Intermediate student lies between these two anchors on every scaled
dimension. For students whose depth is not a multiple of four, the matched
layers are the nearest to uniform spacing.

\section{Experimental Setup}
\label{sec:setup}

\subsection{Emilia transfer data}

We use the English portion of Emilia~\cite{he2024emilia}. Compared with
conventional read-speech corpora such as
LibriSpeech~\cite{panayotov2015librispeech}, Emilia contains substantially
broader variation in speaking style and recording conditions. We select it
because this variability provides a diverse source distribution for
representation transfer; we do not assume that Emilia is universally superior
to read-speech corpora. Although the teacher is multilingual, transfer speech
is English only, matching the language of all five evaluation benchmarks.

Only utterances at least 10\,s long are eligible. Whenever an utterance is
sampled, one reproducible random 10-s crop is drawn. Crop locations may change
across repeated traversals of the same source pool. Audio is resampled to
16\,kHz and no raw-waveform padding is required. We construct five nested
source pools containing 18,000, 36,000, 90,000, 180,000, and 352,139
distinct eligible utterances. Under the 10-s crop protocol these correspond
to 50, 100, 250, 500, and 978.164 crop-hours per traversal (75.0 to
1,466.7~h of full source audio). We refer to the largest condition as
978~h.
Because crop locations change between traversals, the distinct audio actually
seen during training exceeds the nominal pool size: 74.5~h for the 50~h pool
and 1,306~h for the 978~h pool.

\subsection{Fixed teacher-supervision budget}
\label{sec:budget}

The main study combines five student capacities with five nested
transfer-data conditions. We fix the amount of teacher supervision rather
than training each run to convergence, for two reasons. First, the
comparison requires it: if each run trained until its own stopping point,
students with more unique speech or more parameters would also receive
different numbers of updates, and the effects of capacity, data diversity,
and training exposure could not be separated. Second, convergence-based
training was not feasible at this scale: in preliminary runs with
patience-based stopping on 10-s crops, several students had not clearly
converged after roughly 48~GPU-hours and 27 to 30 epochs, and repeating
this for every capacity--data configuration was beyond our compute
budget. Every configuration therefore receives exactly 5000 crop-hours of
teacher-supervised audio. With 10-s crops and batch size 64,
each optimizer update processes 640\,s of speech, yielding
$N_{\mathrm{upd}}=5000\times3600/(64\times10)=28{,}125$ updates for every
run. Consequently, smaller transfer pools are traversed
more frequently within the same supervision budget. The approximate
traversal counts are 100, 50, 20, 10, and 5.1 for the 50 to 978~h pools;
these values are descriptive and are not stopping criteria.

All runs use AdamW with learning rate $2\times10^{-4}$, betas $(0.9,0.98)$,
weight decay 0.01, gradient clipping at 1, BF16 training, a 295-update
warm-up, and cosine learning-rate decay over all 28,125 updates. The
checkpoint with the lowest held-out KD validation loss is retained for
downstream evaluation; in every run of the main grid this was the final
update. The supervision-density study uses the same budget and the 978~h pool. One run
\new{typically} takes 7.6 to 11.7 GPU-hours on a single NVIDIA RTX PRO 6000 Blackwell GPU,
depending on student size.

This protocol equalizes the number of 10-s examples, optimizer updates, and
total teacher-supervised audio exposure across capacity--data
configurations. It does not equalize FLOPs: larger students necessarily
require more computation.

\subsection{Downstream anti-spoofing evaluation}
\label{sec:evaluation}

The downstream evaluation is designed to measure anti-spoofing information
available directly from the distilled representation without task-specific
encoder fine-tuning \new{(Figure~\ref{fig:method}b)}. For each frozen encoder, the final hidden sequence
$H(\x)$ is summarized by concatenating its temporal mean and population
standard deviation:
\begin{equation}
z(\x)=\left[\operatorname{mean}_{t}H_t(\x);\operatorname{std}_{t}H_t(\x)\right].
\label{eq:pool}
\end{equation}
A \texttt{StandardScaler} followed by balanced logistic regression with
$C=1$ is trained using the ASVspoof 2019 LA training partition. The same
pooling, normalization, classifier, and hyperparameters are used for every
encoder. A stronger back-end, a learned weighting of intermediate layers, or
end-to-end fine-tuning would lower absolute EERs for every encoder; our goal
is instead to compare what the frozen encoders themselves carry, so the
absolute EERs reported here, including the teacher's, are not those of a
fully optimized detector. We note that the probed final layer is also one of
the four layers the students are trained to match.

We report equal error rate (EER) on ASVspoof 2019
LA~\cite{todisco2019asvspoof}, ASVspoof 2021 LA and
DF~\cite{liu2023asvspoof2021}, ASVspoof~5~\cite{wang2024asvspoof5}, and
In-the-Wild (ITW)~\cite{muller2022does}. For ASVspoof 2021 LA and DF we use
the official evaluation subset, excluding the hidden and progress subsets;
for ASVspoof~5 we use the full official Track~1 evaluation protocol (680,774
trials). No encoder is trained on these sets, and the probe is trained only
on ASVspoof 2019 LA training data; the five benchmarks were, however, also
used to choose the supervision density (Section~\ref{sec:res_density}). Only ASVspoof 2019 LA is in-domain for
the probe; the others add telephony channels, media codecs, newer attacks and
recordings collected online. To summarize performance across benchmarks, we
additionally report the unweighted mean EER over the five sets. To express how much of the teacher survives, we report for every encoder $m$
and benchmark $d$ its \emph{teacher gap}
\begin{equation}
\Delta_d(m)=\mathrm{EER}_d(m)-\mathrm{EER}_d(\text{XLS-R 1B}),
\label{eq:gap}
\end{equation}
so that $\Delta=0$ means the student matches the teacher. Frozen pretrained
wav2vec~2.0 Base, XLS-R 300M, and the XLS-R 1B teacher are evaluated with
the identical protocol as reference encoders; the teacher reaches 1.36,
6.09, 8.03, 16.02, and 24.02\% EER on the five sets (11.10\% mean).

To estimate run-to-run variation, training was repeated with a second seed;
the median difference in mean EER between the two runs is \new{0.69}~pp.

\subsection{Representational fidelity}
\label{sec:fidelity_setup}

To relate downstream retention to how closely each student reproduces the
teacher, we use two measures. The first is the held-out KD validation loss
of Eq.~\eqref{eq:kdloss}. The second is linear centered kernel alignment
(CKA)~\cite{kornblith2019similarity} between the student's and the teacher's
pooled final-layer embeddings $z(\x)$ on the evaluation audio. For
column-centered feature matrices $X$ and $Y$ computed on the same
utterances,
\begin{equation}
\mathrm{CKA}(X,Y)=\frac{\lVert Y^{\top}X\rVert_F^2}
{\lVert X^{\top}X\rVert_F\,\lVert Y^{\top}Y\rVert_F}.
\end{equation}
Embeddings are standardized with the probe's scaler before CKA is computed.
Because distillation uses only bona fide speech, we compute CKA separately on
the bona fide and the spoofed utterances of each evaluation set, using a
fixed random subsample of at most 50,000 utterances per class.

\section{Results}
\label{sec:results}

\subsection{Effect of supervision density}
\label{sec:res_density}

We trained the 94M student with $K=1$, 2, 4, 6, and 12 matched layers \new{(Table~\ref{tab:kd_density})},
keeping the architecture, transfer data (978~h pool), supervision budget,
and optimization fixed. Matching only the final layer ($K=1$) gives
15.57\% mean EER, and matching every layer ($K=12$) gives the worst result,
16.53\%. The intermediate settings ($K=2$, 4, and 6) perform similarly,
between 14.3\% and 15.2\%, and differ from each other by less than 1~pp.
Training cost differs little across settings (8.80 to 9.17 GPU-hours and
40.3 to 42.1~GiB of peak GPU memory), and the projections are removed after
training, so inference cost is unaffected. We use $K=4$ for all main
experiments. 

\begin{table}[t]
\centering
\caption{\new{Effect of supervision density on the 94M student (978~h pool,
one training run with seed 1337). EER (\%). Table~\ref{tab:main} reports the
two-seed mean of the same $K=4$ configuration.}}
\label{tab:kd_density}
\resizebox{\columnwidth}{!}{%
\begin{tabular}{rrrrrrr}
\toprule
$K$ & ASV19 & 21-LA & 21-DF & ASV5 & ITW & Mean \\
\midrule
1  & 2.62 & 6.05 & 16.15 & 25.32 & 27.71 & 15.57 \\
2  & 2.46 & 5.96 & 13.42 & 25.14 & 25.19 & 14.43 \\
4  & 2.22 & 6.22 & 11.66 & 24.19 & 27.28 & 14.31 \\
6  & 1.98 & 5.18 & 12.46 & 26.88 & 29.62 & 15.22 \\
12 & 2.33 & 5.99 & 15.09 & 28.13 & 31.13 & 16.53 \\
\bottomrule
\end{tabular}}
\end{table}

\subsection{Capacity--data interaction}

Table~\ref{tab:main} reports mean EER across the five evaluation benchmarks
for each student capacity and transfer-data condition. Every cell receives
the same 5000 crop-hour teacher-supervision budget; the columns differ only
in the amount of unique transfer speech available during training. The last
column gives the teacher gap of Eq.~\eqref{eq:gap} for the mean EER,
averaged over the five pools.

\begin{table}[t]
\centering
\caption{Mean EER (\%, lower is better) over five evaluation sets as a
function of student capacity and unique transfer speech. $\bar\Delta$ is the
gap to the XLS-R 1B teacher in percentage points, averaged over pools; for
the pretrained reference encoders it is their own gap.}
\label{tab:main}
\resizebox{\columnwidth}{!}{%
\begin{tabular}{lcccccc}
\toprule
Student & 50 h & 100 h & 250 h & 500 h & 978 h & $\bar\Delta$ \\
\midrule
Tiny         & 15.62 & 15.65 & 15.73 & 15.96 & 15.14 & \new{4.51} \\
Medium       & 15.98 & 15.97 & 15.77 & 15.65 & 15.36 & 4.64 \\
Large        & 15.58 & 14.93 & 14.67 & 14.97 & 14.42 & 3.81 \\
Intermediate & \new{14.98} & \new{14.56} & \new{13.60} & \new{13.48} & \new{13.91} & \new{3.00} \\
Very Large   & 13.65 & 12.99 & 13.61 & 12.76 & 12.76 & 2.05 \\
\midrule
\multicolumn{6}{l}{wav2vec2 Base (pretrained), mean EER 20.01\%} & 8.91 \\
\multicolumn{6}{l}{XLS-R 300M (pretrained), mean EER 12.63\%}    & 1.53 \\
\multicolumn{6}{l}{XLS-R 1B (teacher), mean EER 11.10\%}         & 0.00 \\
\bottomrule
\end{tabular}}
\end{table}

\new{Mean EER generally decreases with capacity. Averaged across the five
transfer-data conditions, it is 15.62\% for Tiny, 15.75\% for Medium, 14.91\%
for Large, 14.11\% for Intermediate, and 13.15\% for Very Large. The
relationship is not strictly monotonic: Tiny and Medium are
indistinguishable.}

The effect of unique transfer speech is much smaller. At every capacity, the
978~h pool yields a lower mean EER than the 50~h pool, by 0.5 to 1.2~pp, but
the trend is not monotonic in pool size: Tiny is worse at 500~h than at
50~h, and Very Large is worse at 250~h than at 100~h. Within a capacity, the
spread across pools (0.6 to \new{1.5}~pp) is \new{smaller than the 2.6~pp range
across capacities}, so no pool can be singled out as optimal for any student.

Nor does it compensate for limited capacity: the Very Large student achieves
\new{13.65\% mean EER with only 50~h, outperforming} every Tiny, Medium, and
Large configuration even at 978~h.
These are observations within the tested \RepKD{} configuration rather than
a universal scaling law.

\begin{figure*}[t]
\centering
\figorbox{\textwidth}{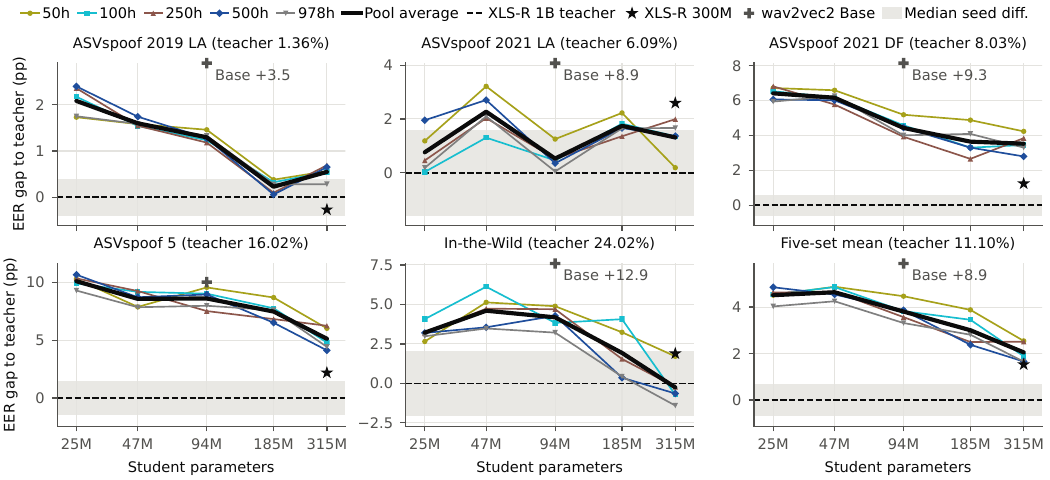}{2.9in}
\caption{EER gap to the XLS-R 1B teacher (percentage points; 0 is the
teacher) against student size, for each benchmark and for the five-set mean.
Thin lines are the five unique transfer pools (50 to 978~h) and the thick
line is their average. The grey band is the median run-to-run difference
on that benchmark. The star marks frozen pretrained XLS-R 300M, which has the
same architecture as the 315M student; the plus marks frozen pretrained
wav2vec~2.0 Base, drawn at the panel edge with its value when off-scale.}
\label{fig:gap}
\end{figure*}

\subsection{How much of the teacher survives}

Figure~\ref{fig:gap} expresses every student relative to the teacher. On
the five-set mean, the gap is 4.5 to 4.6~pp for the 25M and 47M students,
3.8~pp at 94M, \new{3.0~pp at 185M, and 2.1~pp at 315M. Beyond 47M
parameters, each increase in capacity narrows the gap within this budget.} \new{These conclusions also depend on the supervision density, which was
chosen on the 94M student using the same benchmarks and may not be optimal
for every student size.}

Every distilled student remains far closer to the teacher than frozen
pretrained wav2vec~2.0 Base, whose gap is 8.9~pp. At the Large scale, which
shares the Transformer dimensions of wav2vec~2.0 Base, distillation from
XLS-R 1B more than halves the gap left by self-supervised pretraining. The Very
Large student allows the corresponding comparison at the XLS-R 300M
architecture: its mean EER is 0.1 to 1.0~pp worse than frozen pretrained
XLS-R 300M, whose gap is 1.5~pp. Distillation therefore recovers most of the
teacher's utility from at most 1,306~h of distinct speech, but it does not
exceed what the same architecture reaches through large-scale pretraining.

\subsection{Cross-dataset behavior}

The per-benchmark panels of Figure~\ref{fig:gap} show substantial benchmark
dependence, which the aggregate mean EER does not fully characterize. On
ASVspoof 2019 LA, the in-domain benchmark, the gap falls to about 0.2~pp at
185M and stays within about half a point of the teacher at 315M. This
benchmark is close to saturated: every strong encoder reaches 1--2\% EER,
and even pretrained XLS-R 300M lies slightly below the teacher
($-0.27$~pp). On ITW, the 185M student is about \new{2}~pp behind the teacher and
the 315M student matches it (a gap of $-0.26$~pp averaged over pools),
whereas pretrained XLS-R 300M remains 1.9~pp behind. \new{The difference
between the 315M student and XLS-R 300M is about 2~pp}, and the two encoders differ in training data, objective, and
scale, so we do not attribute it to a single cause; a domain match between
web-sourced Emilia speech and web-sourced ITW recordings is one possible
contributor.

\begin{figure}[t]
\centering
\figorbox{\columnwidth}{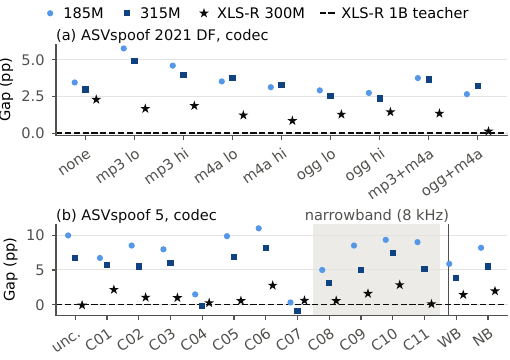}{2.4in}
\caption{EER gap to the teacher per codec condition for the 185M and 315M
students (averaged over pools) and pretrained XLS-R 300M. (a)~ASVspoof 2021
DF; ``none'' is uncompressed audio. (b)~ASVspoof~5; C08 to C11 are 8~kHz
narrowband codecs, and WB and NB pool the wideband and narrowband
conditions.}
\label{fig:condition}
\end{figure}

On ASVspoof 2021 DF and ASVspoof~5, by contrast, the gap does not close. On
2021 DF it is about \new{3.6}~pp at 185M and about 3.5~pp at 315M; on
ASVspoof~5 the 315M student remains about 5.1~pp behind. Pretrained XLS-R
300M is only 1.2 and 2.2~pp behind on these sets. ASVspoof~5 is the hardest
case; there the Tiny student is no better than pretrained wav2vec~2.0 Base.
Both benchmarks label every trial with a codec condition, so we also report
the gap per condition (Figure~\ref{fig:condition}). ASVspoof 2021 DF
compresses audio with common media codecs (MP3, M4A, and Ogg at low and high
bitrates, and two cascades), while ASVspoof~5 uses eleven codec conditions,
seven wideband (C01 to C07) and four narrowband at 8~kHz (C08 to C11), in
addition to uncoded audio. The gap is present under every \new{2021 DF
condition and every ASVspoof~5 condition except C04 and C07}. On 2021
DF, the 315M student trails the teacher by 2.4 to 4.9~pp across codecs,
including 3.0~pp on uncompressed audio. On ASVspoof~5, its gap is 6.7~pp on
uncoded audio, 3.8~pp on wideband codecs, and 5.5~pp on narrowband codecs,
while pretrained XLS-R 300M stays within 2.8~pp of the teacher under every
codec. The residual gap is therefore not confined to compressed audio.

On ASVspoof 2021 LA, run-to-run differences reach 4.7~pp, larger than most
differences between students, so we draw no conclusion from it.

\begin{figure}[t]
\centering
\figorbox{\columnwidth}{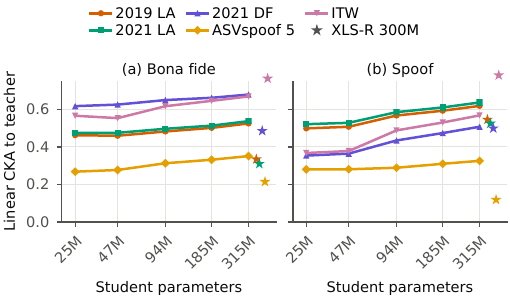}{1.9in}
\caption{Linear CKA between student and teacher final-layer embeddings on
(a) bona fide and (b) spoofed evaluation utterances, against student size.
Each line is averaged over the five transfer pools, whose spread is under
\new{0.03}. Stars mark frozen pretrained XLS-R 300M.}
\label{fig:cka}
\end{figure}

\subsection{Representational fidelity}

Fidelity to the teacher generally rises with capacity and is almost
unaffected by the transfer pool (Figure~\ref{fig:cka}). The held-out KD loss
falls from about 0.70 for Tiny to 0.50 for Intermediate, and only to 0.47
for Very Large. Across all runs, both fidelity measures track the mean
teacher gap, with Spearman $\rho=\new{0.78}$ for KD loss and $\rho=\new{-0.71}$ for bona
fide CKA. Within a single capacity the correlation largely disappears
(median $\rho=0.27$ and \new{$0.04$}), which is expected because EER varies
\new{much less within a capacity than across capacities}.

Fidelity on spoofed audio, which the students never saw during
distillation, is more revealing. On ASVspoof 2021 DF and ITW, every student
reproduces the teacher less faithfully on spoofed than on bona fide
utterances. The deficit is largest for the smallest students, about 0.2 to
0.26 CKA, and narrows with capacity, while pretrained XLS-R 300M shows no
such deficit on these sets. ASVspoof 2021 DF is the clearest case: bona fide
CKA is higher there than on any other benchmark (0.62 to 0.68), yet spoof
CKA stays at 0.51 or below, and this is one of the two benchmarks where the
gap persists. On ASVspoof~5, fidelity is low for both classes (about 0.27 to
0.35), so the shortfall there is not specific to spoofed audio. On ASVspoof
2019 and 2021 LA, by contrast, spoof CKA exceeds bona fide CKA. For the 315M
student, CKA on spoofed audio is lowest on ASVspoof~5 (about 0.33) and
ASVspoof 2021 DF (about 0.51), the two benchmarks with persistent gaps.

Similarity to the teacher \new{also does not determine utility on its own.} On ASVspoof~5, pretrained XLS-R 300M has lower CKA to the teacher
than every distilled student (about 0.21 on bona fide and 0.12 on spoofed
audio), yet its teacher gap is less than half that of the 315M student.
Conversely, on ITW it has higher CKA than every student on both classes
(about 0.76 and 0.78), yet remains 1.9~pp behind the teacher while the 315M
student matches it. One reason is that CKA is computed within each class:
it measures how well the student reproduces the teacher's structure among
bona fide utterances and among spoofed utterances, but not the
bona fide--spoof direction that the probe actually uses. Pooled linear CKA
therefore does not capture everything the probe relies on.

\section{Discussion}
\label{sec:discussion}

Under task-agnostic distillation from a generic teacher, student capacity
sets how much anti-spoofing capability survives \new{under a frozen linear probe}, while unique transfer speech
adjusts the result only modestly and cannot compensate for limited capacity.
\new{The 315M student, less than a third of the teacher's size,}
already retains most of what a frozen probe can extract from XLS-R 1B, and a
few hundred hours of varied bona fide speech suffice to transfer it. What is
not retained is concentrated on ASVspoof 2021 DF and ASVspoof~5, which an
aggregate EER would hide.

The fixed supervision budget defines the scope of these conclusions. It
was chosen so that every capacity--data configuration receives the same
number of examples and updates, which is what allows the effects of capacity
and unique transfer speech to be separated, and because training every
configuration to convergence was computationally infeasible. Within this
budget, the held-out KD loss was still decreasing at the final update of
every run, so our results characterize how much of the teacher survives at a
matched and practical training budget rather than at convergence.
\new{Students of different sizes may, however, improve at different rates
beyond this budget, so longer training could change both the absolute gaps
to the teacher and the differences between students. Tuning each student
separately was likewise beyond our compute budget, so all students share one
configuration: the family scales down the XLS-R 300M architecture, with
depth, width, and head count growing together, and every student uses the
same optimizer settings, learning-rate schedule, and supervision density,
the latter chosen on the 94M student using the evaluation benchmarks. The
results therefore describe this family under one shared recipe rather than
the effect of parameter count in isolation.} \new{Whether the gap keeps narrowing beyond 315M parameters, under larger
budgets, or with recipes tuned for each size} is a natural next step; the four-point MSE
objective and the restriction of the transfer data to English speech
containing no intentionally spoofed audio are further factors our design does
not separate; Emilia is itself web-sourced and processed with source
separation, so it is not guaranteed to be free of all processing
artifacts. The comparison with pretrained XLS-R
300M also shows that resembling the teacher is only one route to useful
anti-spoofing representations. Our findings are
limited to the XLS-R 1B teacher, the controlled student family, Emilia
transfer speech, and the tested training budget. Furthermore, the
experiments equalize teacher-supervised exposure rather than computational
cost, and all conclusions concern frozen representations measured with a
final-layer linear probe.

\section{Conclusion}
\label{sec:conclusion}

We investigated how much of a frozen XLS-R 1B teacher's anti-spoofing
utility survives task-agnostic representational knowledge distillation, and
how student capacity and unique transfer-data availability govern it under a
fixed 5000 crop-hour supervision budget. The mean EER gap to the teacher
falls from 4.6~pp to 2.1~pp between 47M and \new{315M} parameters under this
budget, while twentyfold more unique transfer speech helps only
marginally. The surviving utility is benchmark-dependent: the largest
\new{student comes} within about half a point of the teacher on ASVspoof 2019 LA
and \new{matches} it on In-the-Wild, but not on ASVspoof 2021 DF or ASVspoof~5,
where \new{its} fidelity to the teacher on spoofed audio is also lowest. Future work should examine whether larger supervision budgets, alternative
matching objectives, or more diverse transfer data close the remaining gap
that additional capacity alone does not.

\section*{Acknowledgments}
\new{
This work was supported in part by funding from Google, which was used to
run the GPU experiments. This research was also supported in part through
computational resources and services provided by Advanced Research Computing
at the University of Michigan, Ann Arbor, through the Great Lakes cluster.
}

\section*{Use of Large Language Models}
\new{
Claude Code (Anthropic) and Codex (OpenAI) were used as coding assistants to
implement and run the experiments, under the continuous supervision of the
authors, who designed the experiments and verified the code and results.
Claude (Anthropic) was used to refine the writing of the
manuscript. The authors take full responsibility for all experiments,
results, and text in this paper.
}

{
    \small
    \bibliographystyle{ieeenat_fullname}
    \bibliography{main}

@inproceedings{baevski2020wav2vec,
  author    = {Alexei Baevski and Yuhao Zhou and Abdelrahman Mohamed and Michael Auli},
  title     = {wav2vec 2.0: A Framework for Self-Supervised Learning of Speech Representations},
  booktitle = {Advances in Neural Information Processing Systems},
  volume    = {33},
  pages     = {12449--12460},
  year      = {2020}
}

@inproceedings{babu2022xlsr,
  author    = {Arun Babu and Changhan Wang and Andros Tjandra and Kushal Lakhotia and Qiantong Xu and Naman Goyal and Kritika Singh and Patrick von Platen and Yatharth Saraf and Juan Pino and Alexei Baevski and Alexis Conneau and Michael Auli},
  title     = {{XLS-R}: Self-Supervised Cross-Lingual Speech Representation Learning at Scale},
  booktitle = {Proc. Interspeech},
  pages     = {2278--2282},
  year      = {2022}
}

@inproceedings{chang2022distilhubert,
  author    = {Heng-Jui Chang and Shu-wen Yang and Hung-yi Lee},
  title     = {{DistilHuBERT}: Speech Representation Learning by Layer-Wise Distillation of Hidden-Unit {BERT}},
  booktitle = {Proc. IEEE International Conference on Acoustics, Speech and Signal Processing (ICASSP)},
  pages     = {7087--7091},
  year      = {2022}
}

@inproceedings{lee2022fithubert,
  author    = {Yeonghyeon Lee and Kangwook Jang and Jahyun Goo and Youngmoon Jung and Hoi Rin Kim},
  title     = {{FitHuBERT}: Going Thinner and Deeper for Knowledge Distillation of Speech Self-Supervised Models},
  booktitle = {Proc. Interspeech},
  pages     = {3588--3592},
  year      = {2022}
}

@inproceedings{chang2026usad2,
  author    = {Heng-Jui Chang and Alexander H. Liu and Saurabhchand Bhati and Mrudula Athi and Anton Ratnarajah and Amit Chhetri and James Glass},
  title     = {{USAD} 2.0: Scaling Representation Distillation for Universal Audio Understanding},
  booktitle = {Proc. Interspeech},
  doi       = {10.21437/Interspeech.2026-1296},
  year      = {2026}
}

@inproceedings{liu2024efficient,
  author    = {Andy T. Liu and Yi-Cheng Lin and Haibin Wu and Stefan Winkler and Hung-yi Lee},
  title     = {Efficient Training of Self-Supervised Speech Foundation Models on a Compute Budget},
  booktitle = {Proc. IEEE Spoken Language Technology Workshop (SLT)},
  pages     = {961--968},
  year      = {2024}
}

@inproceedings{lu2024ockd,
  author    = {Jingze Lu and Yuxiang Zhang and Wenchao Wang and Zengqiang Shang and Pengyuan Zhang},
  title     = {One-Class Knowledge Distillation for Spoofing Speech Detection},
  booktitle = {Proc. IEEE International Conference on Acoustics, Speech and Signal Processing (ICASSP)},
  pages     = {11251--11255},
  year      = {2024}
}

@inproceedings{he2024emilia,
  author    = {Haorui He and Zengqiang Shang and Chaoren Wang and Xuyuan Li and Yicheng Gu and Hua Hua and Liwei Liu and Chen Yang and Jiaqi Li and Peiyang Shi and Yuancheng Wang and Kai Chen and Pengyuan Zhang and Zhizheng Wu},
  title     = {Emilia: An Extensive, Multilingual, and Diverse Speech Dataset for Large-Scale Speech Generation},
  booktitle = {Proc. IEEE Spoken Language Technology Workshop (SLT)},
  pages     = {885--890},
  year      = {2024}
}

@inproceedings{panayotov2015librispeech,
  author    = {Vassil Panayotov and Guoguo Chen and Daniel Povey and Sanjeev Khudanpur},
  title     = {Librispeech: An {ASR} Corpus Based on Public Domain Audio Books},
  booktitle = {Proc. IEEE International Conference on Acoustics, Speech and Signal Processing (ICASSP)},
  pages     = {5206--5210},
  year      = {2015}
}

@inproceedings{todisco2019asvspoof,
  author    = {Massimiliano Todisco and Xin Wang and Ville Vestman and Md. Sahidullah and H{\'e}ctor Delgado and Andreas Nautsch and Junichi Yamagishi and Nicholas Evans and Tomi H. Kinnunen and Kong Aik Lee},
  title     = {{ASVspoof} 2019: Future Horizons in Spoofed and Fake Audio Detection},
  booktitle = {Proc. Interspeech},
  pages     = {1008--1012},
  year      = {2019}
}

@article{liu2023asvspoof2021,
  author    = {Xuechen Liu and Xin Wang and Md Sahidullah and Jose Patino and H{\'e}ctor Delgado and Tomi Kinnunen and Massimiliano Todisco and Junichi Yamagishi and Nicholas Evans and Andreas Nautsch and Kong Aik Lee},
  title     = {{ASVspoof} 2021: Towards Spoofed and Deepfake Speech Detection in the Wild},
  journal   = {IEEE/ACM Transactions on Audio, Speech, and Language Processing},
  volume    = {31},
  pages     = {2507--2522},
  year      = {2023}
}

@inproceedings{wang2024asvspoof5,
  author    = {Xin Wang and H{\'e}ctor Delgado and Hemlata Tak and Jee-weon Jung and Hye-jin Shim and Massimiliano Todisco and Ivan Kukanov and Xuechen Liu and Md Sahidullah and Tomi H. Kinnunen and Nicholas Evans and Kong Aik Lee and Junichi Yamagishi},
  title     = {{ASVspoof} 5: Crowdsourced Speech Data, Deepfakes, and Adversarial Attacks at Scale},
  booktitle = {The Automatic Speaker Verification Spoofing Countermeasures Workshop (ASVspoof 2024)},
  pages     = {1--8},
  year      = {2024}
}

@inproceedings{muller2022does,
  author    = {Nicolas M. M{\"u}ller and Pavel Czempin and Franziska Diekmann and Adam Froghyar and Konstantin B{\"o}ttinger},
  title     = {Does Audio Deepfake Detection Generalize?},
  booktitle = {Proc. Interspeech},
  pages     = {2783--2787},
  year      = {2022}
}

@inproceedings{kornblith2019similarity,
  author    = {Simon Kornblith and Mohammad Norouzi and Honglak Lee and Geoffrey Hinton},
  title     = {Similarity of Neural Network Representations Revisited},
  booktitle = {Proc. International Conference on Machine Learning (ICML)},
  pages     = {3519--3529},
  year      = {2019}
}

@article{hinton2015distilling,
  author    = {Geoffrey Hinton and Oriol Vinyals and Jeff Dean},
  title     = {Distilling the Knowledge in a Neural Network},
  journal   = {arXiv preprint arXiv:1503.02531},
  year      = {2015}
}

@inproceedings{tak2022wav2vec,
  author    = {Hemlata Tak and Massimiliano Todisco and Xin Wang and Jee-weon Jung and Junichi Yamagishi and Nicholas Evans},
  title     = {Automatic Speaker Verification Spoofing and Deepfake Detection Using wav2vec 2.0 and Data Augmentation},
  booktitle = {Proc. Odyssey: The Speaker and Language Recognition Workshop},
  pages     = {112--119},
  year      = {2022}
}

@inproceedings{wang2022investigating,
  author    = {Xin Wang and Junichi Yamagishi},
  title     = {Investigating Self-Supervised Front Ends for Speech Spoofing Countermeasures},
  booktitle = {Proc. Odyssey: The Speaker and Language Recognition Workshop},
  pages     = {100--106},
  year      = {2022}
}

@inproceedings{ashihara2022deep,
  author    = {Takanori Ashihara and Takafumi Moriya and Kohei Matsuura and Tomohiro Tanaka},
  title     = {Deep versus Wide: An Analysis of Student Architectures for Task-Agnostic Knowledge Distillation of Self-Supervised Speech Models},
  booktitle = {Proc. Interspeech},
  pages     = {411--415},
  year      = {2022}
}

@inproceedings{peng2023dphubert,
  author    = {Yifan Peng and Yui Sudo and Shakeel Muhammad and Shinji Watanabe},
  title     = {{DPHuBERT}: Joint Distillation and Pruning of Self-Supervised Speech Models},
  booktitle = {Proc. Interspeech},
  pages     = {62--66},
  year      = {2023}
}

@inproceedings{yang2021superb,
  author    = {Shu-wen Yang and Po-Han Chi and Yung-Sung Chuang and Cheng-I Jeff Lai and Kushal Lakhotia and Yist Y. Lin and Andy T. Liu and Jiatong Shi and Xuankai Chang and Guan-Ting Lin and Tzu-Hsien Huang and Wei-Cheng Tseng and Ko-tik Lee and Da-Rong Liu and Zili Huang and Shuyan Dong and Shang-Wen Li and Shinji Watanabe and Abdelrahman Mohamed and Hung-yi Lee},
  title     = {{SUPERB}: Speech Processing Universal PERformance Benchmark},
  booktitle = {Proc. Interspeech},
  pages     = {1194--1198},
  year      = {2021}
}
}

\end{document}